\documentclass[aps,prc,reprint,superscriptaddress]{revtex4-2}
\usepackage{amsmath}
\usepackage{braket}
\usepackage{simpler-wick}
\usepackage{amssymb}
\usepackage{dsfont}
\usepackage{mathtools}
\usepackage[dvipsnames]{xcolor}

\draft

\begin{document}

\title{Fully self-consistent finite amplitude method calculations of isobaric analogue states using the Gogny D1S interaction}

\author{M. Hellgren}
\email{Matti.HELLGREN@cea.fr}
\affiliation{CEA, DES, IRESNE, DER, SPRC, F-13108 Saint Paul Lez Durance, France}
\author{S. Sainato}
\email{Steve.SAINATO@cea.fr}
\affiliation{CEA, DES, IRESNE, DER, SPRC, F-13108 Saint Paul Lez Durance, France}
\author{M. Frosini}
\email{Mikael.FROSINI@cea.fr}
\affiliation{CEA, DES, IRESNE, DER, SPRC, F-13108 Saint Paul Lez Durance, France}
\author{A. Pastore}
\email{Alessandro.PASTORE@cea.fr}
\affiliation{CEA, DES, IRESNE, DER, SPRC, F-13108 Saint Paul Lez Durance, France}
\author{S. Péru}
\email{sophie.peru-desenfants@cea.fr}
\affiliation{CEA, DAM, DIF, F-91297 Arpajon, France}
\author{P. Tamagno}
\email{Pierre.TAMAGNO@cea.fr}
\affiliation{CEA, DES, IRESNE, DER, SPRC, F-13108 Saint Paul Lez Durance, France}

\date{\today}

\begin{abstract}
We present the first implementation of the proton-neutron quasi-particle finite amplitude method for a finite-range Gogny interaction. The method is applied to the description of isobaric analogue states in isotopic and isotonic chains at the $N=50$ and $Z=50$ shell closures. Our results for the energies of these states are in good agreement with the available experimental data. The well-known sum rules fulfilled by $\beta$-decay transitions are demonstrated analytically and verified numerically. We compare results from calculations using the exact implementation of the Coulomb interaction in the HFB to calculations using Slater approximation. Special attention was also given to the importance of the self-consistency regarding the interaction at different stages of the calculations, as well as the origin and impact of the unphysical contributions to the response arising from the choice of the external charge-exchange operator. Finally, we present a method for purifying the resulting transition strengths from unphysical contributions by the addition of counter terms.
\end{abstract}

\maketitle

\section{Introduction}
\label{sec:introduction}
Collective excitations in atomic nuclei provide valuable insight into the underlying nuclear many-body dynamics. In particular, high-lying collective modes offer a sensitive probe to aspects of the effective nuclear interaction that may have only a limited impact on ground-state (g.s.) observables \cite{bortigan2023giant,you99,tri08,roc13,Colo_review}, while the study of collectivity as a phenomenon itself can be useful in the context of nuclear many-body methods \cite{Rove_review, Matsuyanagi:2010df, Niksic:2011sg}. Collective excitations which break isospin are of particular interest, as they mediate a variety of charge-changing nuclear reactions \cite{ring1980nuclear}. Of these, ordinary $\beta$ decay is perhaps the most notable example due to its ubiquity. Realistic theoretical descriptions of charge-changing collective modes can therefore be essential for accurate calculations of decay rates of nuclei involved in both technological industrial applications, as well as for fundamental research in nuclear physics. The latter of these include, among others, the neutron-rich nuclei produced in the astrophysical $r$-process \cite{Burbidge:1957vc}, of which many still remain unmeasured at the present \cite{Martinez-Pinedo:2023bkp}, and the nuclei involved in the reactor antineutrino anomaly \cite{Hayes:2016qnu, Zhang:2023zif, Perisse:2023efm}. Collective states are also important in other, more complicated and exotic charge-changing semi-leptonic weak nuclear processes involving higher momentum exchanges, such as ordinary muon capture \cite{Kolbe:1994nh, Kolbe:2000av, Giannaka:2015zga, Jokiniemi:2019nne, Jokiniemi:2019lsu}, neutrinoless double-$\beta$ decay \cite{Gomez-Cadenas:2023vca, Suhonen:2017krv, Terasaki:2025deo, Ejiri:2022zdg}, and neutrino scattering \cite{Hellgren:2025gvf}.

The simplest charge-exchange excitation is known as the isobaric analogue state (IAS) \cite{harchol1966excitation,heyde1976microscopic}, which is a state reached via a transition where a neutron is transformed into a proton without changing any of the single-particle quantum numbers of the nucleon aside from isospin. The IAS plays an important role as a sensitive probe of the isospin-breaking sector of the nuclear Hamiltonian and has therefore been the subject of several studies in recent years \cite{loc2014charge,roca2016fully,sagawa2019collective,danielewicz2014symmetry}. The proton-neutron quasiparticle random-phase approximation (pnQRPA) is a well-established tool for studying such excitations, as it provides a unified description of single-particle and collective degrees of freedom \cite{Suhonen:2007vjh}. QRPA-based approaches have consequently been extensively applied to a broad range of nuclear-structure problems \cite{Suhonen:1988ewz,Engel:1999tr,Borzov:2000ve,Fracasso:2005yi}. However, conventional matrix formulations of (pn)QRPA, hereafter denoted as M(pn)QRPA, require the storage and diagonalization of large matrices, resulting in substantial memory and computational costs. These difficulties become particularly pronounced for finite-range interactions such as the Gogny interaction\cite{Decharge:1979fa}, for which the computational burden associated with the calculation of the matrix elements of the residual interaction can be notable \cite{peru2011giant}. To this, the finite-amplitude method (FAM) applied to the computation of pnQRPA transition strengths \cite{Mustonen:2014bya} provides a fast and lightweight computational alternative to the MpnQRPA, that is highly parallelizable and scalable.

FAM was originally introduced in nuclear physics for the computation of RPA transition strengths of charge-conserving operators \cite{Nakatsukasa:2007qj}. The formalism was later extended for the description of open-shell medium-mass nuclei in the form of QRPA-FAM \cite{Avogadro:2011gd}, which was then expanded to pnQRPA-FAM by introducing charge-changing operators into the formalism \cite{Mustonen:2014bya}. In pnQRPA-FAM, a weak external charge-changing field, represented by an operator mediating the transition of interest, induces fluctuations in the nuclear density, which are described by a linear response equation \cite{ring1980nuclear}. This equation can be solved fast in an iterative manner for a chosen excitation energy, which yields the transition strength. In the limit of a vanishing external field, the pnQRPA-FAM equations reduce to the conventional MpnQRPA equations. The pnQRPA-FAM has been utilized previously in the computation of $\beta$-decay half-lives in allowed and first-forbidden decays utilizing a Skyrme energy-density functional \cite{Mustonen:2014bya, Mustonen:2015sfa, Ney:2020mnx}. Implementing the charge-conserving QRPA-FAM using a finite-range Gogny interaction has been recently discussed and explored \cite{beaujeault2023zero,beaujPHD,zar24}, and a natural continuation of this approach is the development of a pnQRPA-FAM implementation based on such interaction.

An important feature of the Gogny interaction is that the same nucleon-nucleon interaction can be used consistently in both the particle-hole (ph) and particle-particle (pp) channels, thereby allowing for a fully consistent description of the underlying nuclear dynamics \cite{Peru:2014yga}. The Gogny D1-family interactions are widely adopted in the field of nuclear structure. and they have already been employed to study Fermi and Gamow--Teller (GT) transitions within the MpnQRPA framework \cite{Martini:2014ura,Deloncle:2017oyg,Andel:2020fqm}, providing a valuable benchmark for our new pnQRPA-FAM implementation.

In this article we study Fermi transition strengths and resulting IAS energies obtained from them for the nuclei in the $N=50$ and $Z=50$ isotonic and isotopic chains, from $^{72}$Ti to $^{98}$Cd and $^{102-132}$Sn, using the pnQRPA-FAM built on top of an underlying Hartree-Fock-Bogoliubov (HFB) state. Particular attention is paid to the self-consistency of the interactions used at the HFB and pnQRPA-FAM stages, as it has been demonstrated in prior studies \cite{Paar:2004re, Fracasso:2005yi, Niu:2016grq, Borzov:2020cov} that forgoing self-consistency in favour of using different interactions at the HFB and pnQRPA stages, specifically in the pairing-channel, can result in unphysical fragmentation of the peak associated with the IAS.

For the nuclear interaction, we utilize the Gogny D1S interaction \cite{Decharge:1979fa, Berger:1991zza} with the full Coulomb (direct + exchange) term, which is also included in the pairing-channel. The original Gogny interactions were fitted using only the direct contribution of the Coulomb interaction at the HFB level with the contribution of the missing exchange term included in the binding energy only via the Slater approximation. Finally, we address an issue specific to the proton-neutron variant of the QRPA-FAM: contamination of the transition strength by unphysical contributions that can dominate over the physical response as a consequence of the non-Hermitian nature of the charge-changing transition operators. We discuss the origin of this contamination and present one method for removing it, which is particularly well-suited for the case of Fermi transitions, and demonstrate it by computing $\beta^+$ Fermi transition for one nucleus considered in this paper.

This article is organized as follows. In section \ref{sec:theory} we provide a brief review of the underlying pnQRPA-FAM formalism along with discussion on the model independent sum rules fulfilled in allowed $\beta$ decay in the context of pnQRPA-FAM. In section \ref{sec:results} we present the results for the $\beta^-$ pnQRPA-FAM Fermi strength distributions for the selected nuclei, and the IAS energies obtained from them. We present a numerical check for the sum rule and benchmark with a corresponding MpnQPRA calculation. We also present and discuss result comparing Coulomb direct vs. direct + exchange, self-consistent vs. self-inconsistent pairing channel interaction at the pnQRPA-FAM level, and the aforementioned $\beta^+$ transition results. In section \ref{sec:conclusions} we summarize our main results and discuss possible directions for future work.

\section{Theory}
\label{sec:theory}
In pnQRPA the initial state of the mother nucleus is modelled as the correlated pnQRPA g.s. $\ket{\textrm{pnQRPA}}$, and the excited states $\ket{A_{\omega}}\equiv Q^{\dagger}_{\omega}\ket{\textrm{pnQRPA}}$ are described as phonons built on top of it from HFB quasiparticle creation (annihilation) operators $\beta^{\dagger}$ ($\beta$) as by \cite{ring1980nuclear}
\begin{equation}
    Q^{\dagger}_{\omega} = \sum_{\pi\nu}\left(X_{\pi\nu}^{\omega}\beta^{\dagger}_{\pi}\beta^{\dagger}_{\nu} - Y_{\pi\nu}^{\omega}\beta_{\pi}\beta_{\nu}\right).
\end{equation}
We denote proton(neutron) indices by $p$($n$) and $\pi$($\nu$) in single-particle (s.p.) and q.p. basis, respectively. The phonon amplitudes $\mathsf{X}^{\omega}$ and $\mathsf{Y}^{\omega}$, and the eigenenergies $\Omega_{\omega}$ can then be obtained by solving the MpnQRPA equation \cite{Suhonen:2007vjh}
\begin{equation}
    \begin{pmatrix}
    \mathsf{A}&\mathsf{B}\\-\mathsf{B}^*&-\mathsf{A}^*
    \end{pmatrix}\begin{pmatrix}
    \mathsf{X}^{\omega}\\\mathsf{Y}^{\omega}
    \end{pmatrix} = \Omega_{{\omega}}\begin{pmatrix}
    \mathsf{X}^{\omega}\\\mathsf{Y}^{\omega}
    \end{pmatrix}.
\end{equation}
As by standard second quantization techniques \cite{Suhonen:2007vjh,sakurai2011modern}, the amplitudes can then be used to compute the one-body transition densities, which contain the many-body properties nuclear model, and they can then be used to compute the transition strengths of any one-body operator. The computation of the needed expectation values is usually done by utilizing the quasiboson approximation, which is equivalent to using the HFB state $\ket{0}$ as an effective vacuum. The pnQRPA-FAM provides a computationally fast alternative for the computation of the transition strengths between the g.s. and phonon states by forgoing the exact solution of the pnQRPA eigenvalue problem in favour of computing the response of the system to a weak charge-changing field by iterative means.

The equations of the pnQRPA-FAM formalism have been derived in \cite{Mustonen:2014bya}, to which we refer to for the details and notations. We briefly review the key equations here. Starting from the time-dependent HFB equation, the linear response of the system to a weak time-dependent field denoted by the one-body operator $\hat{F}(t)$ is described equations
\begin{equation}
    \label{eq:pnQFAM}
    \begin{cases}
        &(E_{\pi} + E_{\nu} - \omega)X_{\pi\nu}(F;\,\omega) + \delta H^{20}_{\textrm{q.p.},\pi\nu}(\omega) = -F^{20}_{\pi\nu}\\&(E_{\pi} + E_{\nu} + \omega)Y_{\pi\nu}(F;\,\omega) + \delta H^{02}_{\textrm{q.p.},\pi\nu}(\omega) = -F^{02}_{\pi\nu}
    \end{cases},
\end{equation}
where $\mathsf{X}(\omega)$ and $\mathsf{Y}(\omega)$ (leaving their dependence on the operator $F$ implicit for now) represent the perturbations of the quasiparticle (q.p.) basis generalized density matrix
\begin{equation}
    \delta\mathcal{R}_{\textrm{q.p.}}(\omega) = \begin{pmatrix}
    0&\mathsf{X}(\omega)\\-\mathsf{Y}(\omega)&0
    \end{pmatrix} = \mathcal{W}^{\dagger}\delta\mathcal{R}_{\textrm{s.p.}}(\omega)\mathcal{W}.
\end{equation}
The matrix $\mathcal{W}^{\dagger}$ is the Bogoliubov transformation matrix \cite{ring1980nuclear}. In single-particle (s.p.) basis we can write
\begin{equation}
    \label{eq:perturbed_density_sp}
    \delta\mathcal{R}_{\textrm{s.p.}}(\omega) = \begin{pmatrix}\delta\rho(\omega)&\delta\kappa(\omega)\\-\delta\kappa^*(\omega)&-\delta\rho^*(\omega)\end{pmatrix},
\end{equation}
in terms of the perturbations of the HFB densities $\rho$ and $\kappa$.

Equation (\ref{eq:pnQFAM}) can be solved iteratively for the perturbations of the density matrix in a fast manner by utilizing the generalized minimal residue method \cite{gmres}. For this, we need the perturbations of the off-diagonal parts $\delta H^{20}_{\textrm{q.p.},\pi\nu}(\omega)$ and $\delta H^{02}_{\textrm{q.p.},\pi\nu}(\omega)$ of the q.p. basis matrix
\begin{equation}
    \begin{split}
        &\delta\mathcal{H}_{\textrm{q.p.}} = \begin{pmatrix}
    \delta H^{11}_{\textrm{q.p.}}&\delta H^{20}_{\textrm{q.p.}}\\-\delta H^{02}_{\textrm{q.p.}}&-\delta H^{11\textrm{T}}_{\textrm{q.p.}}
    \end{pmatrix} = \mathcal{W}\begin{pmatrix}
    \delta h&\delta\Delta\\-\delta\Delta^{*}&-\delta h^*
    \end{pmatrix}\mathcal{W}^{\dagger}.
    \end{split}
\end{equation}
To obtain the required perturbations on the rhs we use explicit linearization \cite{beaujPHD}, which is a more numerically stable alternative to numerical differentiation, which was commonly used in FAM solvers in the past \cite{kor15}. The explicit expressions for the various perturbations read
\begin{equation}
    \label{eq:mean-field_hamiltonian_perturbation}
    \begin{split}
        &\delta h_{ij} = \sum_{kl}\frac{\delta \Gamma_{ij}}{\delta\rho_{kl}}\delta\rho_{kl} + \sum_{kl}\frac{\delta\partial\Gamma_{ij}}{\delta\rho_{kl}}\delta\rho_{kl} \\& + \sum_{kl}\frac{\delta\partial\Gamma_{ij}}{\delta\kappa_{kl}}\delta\kappa_{kl} + \sum_{kl}\frac{\delta\partial\Gamma_{ij}}{\delta\kappa^*_{kl}}\delta\kappa^*_{kl},
    \end{split}
\end{equation}
and
\begin{equation}
    \label{eq:pairing_field_perturbation}
    \delta\Delta_{ij} = \sum_{kl}\frac{\delta\Delta_{ij}}{\delta\kappa_{kl}}\delta\kappa_{kl},
\end{equation}
where the rearrangement terms $\partial\Gamma$ in the HFB mean-field Hamiltonian $h = \Gamma + \partial\Gamma + \Delta$ originate from the density dependence of the Gogny D1S interaction.

Following closely the derivation of \cite{Nakatsukasa:2007qj}, equation (\ref{eq:pnQFAM}) can be solved for the perturbations of the density matrix for a complex energy $\omega = \Omega + \textrm{i}\gamma$, which can then be related to the transition strengths according to equations
\begin{equation}
    S(F;\omega) = \sum_{\pi\nu}\left[F^{20*}_{\pi\nu}X_{\pi\nu}(F;\,\omega) + F^{02*}_{\pi\nu}Y_{\pi\nu}(F;\,\omega)\right].
\end{equation}
and
\begin{equation}
    \label{eq:pnQFAM_strength}
    \begin{split}
        &-\frac{1}{\pi}\textrm{Im}\,S(F;\omega) = \\& \frac{\gamma}{\pi}\sum_{\chi}\left[\frac{|\braket{A_{\chi}|\hat{F}|\textrm{pnQRPA}}|^2}{(\Omega - \Omega_{\chi})^2 + \gamma^2} - \frac{|\braket{A_{\chi}|\hat{F}^{\dagger}|\textrm{pnQRPA}}|^2}{(\Omega + \Omega_{\chi})^2 + \gamma^2}\right].
    \end{split}
\end{equation}
The latter of these equations defines the pnQRPA-FAM strength function. It can be seen from equation (\ref{eq:pnQFAM_strength}) that the pnQRPA-FAM strength function of the transition operator $\hat{F}$ for a given excitation energy $\Omega$ evaluated at an imaginary distance $\gamma$ above the real axis is just the difference of two pnQRPA strength distributions both smeared with a Lorentzian with width parameter $\gamma$: the strength distribution of the operator $\hat{F}$ and the strength distribution of its hermitian conjugate $\hat{F}^{\dagger}$ reflected to the negative side of the real axis. The latter vanishes in the $\gamma\rightarrow0$ limit when considering positive energies $\Omega$, but the pnQRPA-FAM strength is always contaminated by these unphysical peaks centered on negative energy eigenvalues. This is discussed further in section \ref{sec:contaminations}.

Equation (\ref{eq:pnQFAM}) can be solved on a 1D-grid of energies $\Omega$ for the chosen operator $\hat{F}$ and value of the smearing parameter, and the corresponding pnQRPA-FAM strength function can be constructed on this interval. These calculations can be ran in parallel, since the response of the system for an energy $\omega$ does not depend on its neighbouring values. In this paper we focus on the Fermi transition operators for $\beta^-$ and $\beta^+$ decays
\begin{equation}
    \label{eq:Fermi_operator}
    \hat{F}_{-} = \sum_{pn}f_{pn}c^{\dagger}_{p}c_{n},\quad\textrm{and}\quad\hat{F}_{+} = \sum_{pn}f_{np}c^{\dagger}_{n}c_{p}.
\end{equation}
where
\begin{equation}
    f_{pn} \equiv \braket{p|\hat{\tau}_{-}|n} = \delta_{n_pn_n}\delta_{j_pj_n}\delta_{l_pl_n}\delta_{m_pm_n}\delta_{t_p-t_n}
\end{equation}
and $c^{\dagger}$ ($c$) are the s.p. basis creation (annihilation) operators.  It is worth noting that clearly $\hat{F}_{-}^{\dagger} = \hat{F}_{+}$. The Fermi operator derives from $\beta$-decay theory, where at the leading order (in the allowed limit) the complicated decay transition operators reduce to it and the Gamow-Teller (GT) operators \cite{Krane:1987ky}.

The pnQRPA fulfils the well-known Fermi transition sum rule \cite{Suhonen:2007vjh}
\begin{equation}
    \sum_{\chi}\left(|\braket{A_{\chi}|\hat{F}_{-}|0}|^2 - |\braket{A_{\chi}|\hat{F}_{+}|0}|^2\right) = N-Z
\end{equation}
where $N$ and $Z$ are the neutron and proton numbers, respectively. We can verify that the pnQRPA-FAM strength distribution of equation (\ref{eq:pnQFAM_strength}) satisfies the above sum rules by integrating wrt $\Omega$ over $[0,\,\infty[$. This results in
\begin{equation}
    \begin{split}
        &\int_0^{\infty}\textrm{d}\Omega\frac{\textrm{d}B_{\mp}}{\textrm{d}\omega} = \frac{1}{2}\sum_{\chi}\left(|\braket{A_{\chi}|\hat{F}_{\mp}|0}|^2 - |\braket{A_{\chi}|\hat{F}_{\pm}|0}|^2\right) \\& +\frac{1}{\pi}\sum_{\chi}\arctan\left(\frac{\Omega_{\chi}}{\gamma}\right)\left(|\braket{A_{\chi}|\hat{F}_{\mp}|0}|^2 +|\braket{A_{\chi}|\hat{F}_{\pm}|0}|^2\right),
    \end{split}
\end{equation}
and thus
\begin{equation}
    \int_0^{\infty}\textrm{d}\Omega\frac{\textrm{d}B_{-}}{\textrm{d}\omega} - \int_0^{\infty}\textrm{d}\Omega\frac{\textrm{d}B_{+}}{\textrm{d}\omega} = N - Z.
\end{equation}
Hence the pnQRPA-FAM transition strength fulfills the exact same sum rules as in MpnQRPA. Owing to the symmetry $F_{-}^{\dagger} = F_{+}$ it is also possible to integrate directly over $]-\infty,\infty[$ and get
\begin{equation}
    \label{eq:combined_sum_rule}
    \int_{-\infty}^{\infty}\textrm{d}\Omega\frac{\textrm{d}B_{\mp}}{\textrm{d}\omega} = \pm\left(N-Z\right).
\end{equation}
In practice, this sum rule is useful for the validation of the numerical accuracy of the solution. However, it does not guarantee that no terms are missing from the residual interaction, and it is satisfied equally well in self-consistent and non-self-consistent calculations.

\section{Results}
\label{sec:results}
\subsection{Numerical checks and IAS energies in the $N=50$ and $Z=50$ isotonic and isotopic chains}
\label{sec:main_results}
The pnQRPA-FAM formalism has been implemented within PAN@CEA \cite{panacea}, a library of theoretical methods and algorithms to solve the nuclear many-body problem in a spherical harmonic-oscillator (HO) basis. We set the maximum number of HO shells in our basis to $N_{\max}=10$, a fairly typical value in QRPA calculations \cite{Chimanski:2023qnf}, after we found it to be sufficient for the purposes of converging the normalized IAS energies discussed below. For the oscillator lengths we used the Blomqvist-Molinari formula \cite{Blomqvist:1968zz}
\begin{equation}
    \hbar\omega = (45A^{-1/3} - 25A^{-2/3})\,\textrm{MeV}.
\end{equation}
We imposed parity, isospin and axial symmetries in the underlying HFB calculation, and utilized one- and two-body center-of-mass correction. For our analysis, we use the Gogny D1S interaction. Here the Coulomb exchange term is explicitly included in HFB matrices for both particle-hole and particle-particle channels, while we still neglect the contribution of the spin-orbit term in the pairing channel in order to avoid dealing with divergent terms \cite{bulgac2002renormalization}. The impact on IAS of the exact treatment of the exchange Coulomb contribution in HFB fields is discussed in Section \ref{sec:pairing}. We have benchmarked our new pnQRPA-FAM code with the existing MpnQRPA one under the same conditions \footnote{With respect to previous work published in Ref. \cite{Martini:2014ura}, the D1S interaction is used, the two-body center of mass correction is included in HFB and in pnQRPA, both the direct and exchange parts of the Coulomb interaction are included in HFB fields and the HO length is imposed by the Blomqvist-Molinari formula \cite{Blomqvist:1968zz}.}, obtaining results in very good agreement with each other, which validates our implementation of the formalism.

We have normalized the IAS energies presented in this paper with respect to either the mother or daughter nucleus g.s. The procedure we have utilized for this work has been discussed in more detail in the Appendix of \cite{Yuksel:2019sll}. This is not the only way to normalize the results, and an alternative approach exists \cite{Martini:2014ura}. To briefly review the normalization method used, we note that the pnQRPA eigenenergies $\Omega_{\textrm{IAS}}$ of the isobaric analogue states are not the physical energies $E_{\textrm{IAS},\,\textrm{M}}$ and $E_{\textrm{IAS},\,\textrm{D}}$ wrt the mother or daughter nucleus respectively. The energies $\Omega_{\textrm{IAS}}$ and $E_{\textrm{IAS},\,\textrm{M}}$ are related according to
\begin{equation}
    \label{eq:normalization_MN}
    \Omega_{\textrm{IAS}} = E_{\textrm{IAS},\,\textrm{M}} - (m_p - m_n)c^2 - (\lambda_{\pi} - \lambda_{\nu}),
\end{equation}
where $\lambda_{p}$ and $\lambda_{n}$ are the proton and neutron chemical potentials. Correspondingly, we can relate $E_{\textrm{IAS},\,\textrm{D}}$ to $\Omega_{\textrm{IAS}}$ by
\begin{equation}
    \label{eq:normalization_DN}
    E_{\textrm{IAS},\,\textrm{D}} = \Omega_{\textrm{IAS}} - \Delta B_{\textrm{M}-\textrm{D}} + (\lambda_{\pi} - \lambda_{\nu}),
\end{equation}
where $\Delta B_{\textrm{M}-\textrm{D}} = \Delta M_{\textrm{D}-\textrm{M}} + \Delta np$ is the difference between the binding energies of the mother and daughter nuclei, defined in terms of the mass difference $\Delta M_{\textrm{D}-\textrm{M}}$ of the daughter and mother nucleus and of a neutron and a proton $\Delta np$.

\begin{figure}[h]
  \centering
  \includegraphics[width=\columnwidth]{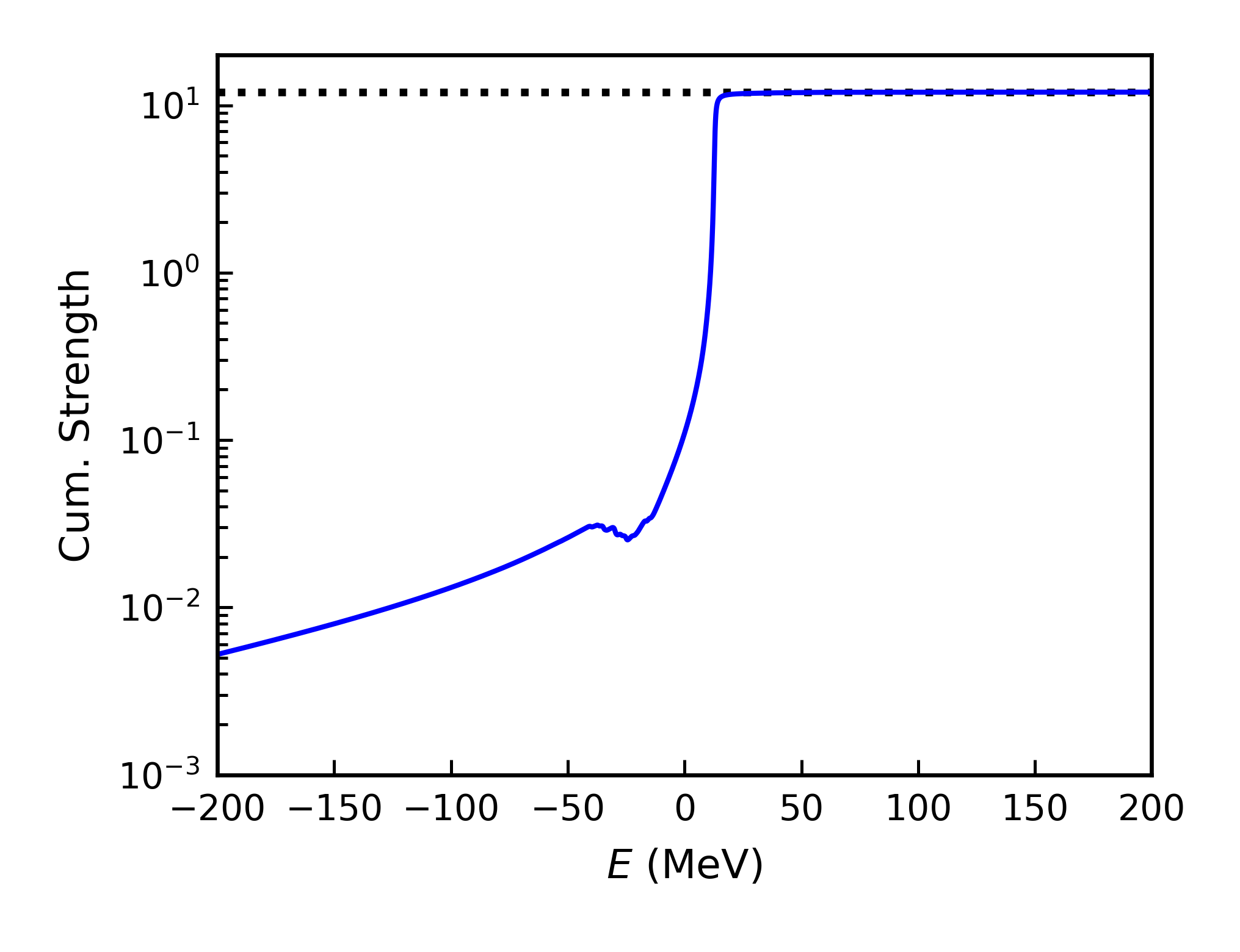}
  \caption{The cumulative $\beta^{-}$ pnQRPA-FAM Fermi strength for $^{88}$Sr from -200 MeV to 200 MeV. The exact sum rule is also plotted for comparison as a horizontal dashed line.}
  \label{fig:cumulative_sum_rule}
\end{figure}

We conducted two additional numerical checks to further validate our implementation. Firstly, as the Coulomb interaction is the only term breaking isospin invariance, the IAS should appear at zero energy when it is switched off \cite{lane1980random}. This was tested for $^{116}$Sn, proving that $\Omega_{\textrm{IAS}}$ goes to zero once corrected for the chemical potentials as by $\Omega_{\textrm{IAS}} - \lambda_{\pi} + \lambda_{\nu}$. Secondly, we numerically checked the Fermi transition sum rule discussed in Section \ref{sec:theory} for the nucleus $^{88}$Sr, in order to demonstrate the convergence of the rule in pnQRPA-FAM calculations. For this nucleus the exact $\beta^{-}$ sum rule computed as by equation (\ref{eq:combined_sum_rule}) is $N-Z=12$, while numerical integration on the finite interval $[E_{\textrm{min}},\,E_{\textrm{max}}] \equiv [-200,\,200]$ MeV resulted in 11.9918. We illustrate the cumulative sum of the strength in Fig. \ref{fig:cumulative_sum_rule}.
For comparison, we also computed the sum rule by utilizing the aforementioned HFB+MpnQRPA code, for which the result was the exact sum rule up to 3 decimal places. The pnQRPA-FAM sum rule is not as converged due to the Lorentzian smearing of the states, which causes a part of the strength for any particular state inside the interval to "escape" outside of it in the tails of the Lorentzian. After smearing the MpnQRPA results with Lorentzians of width equal to our pnQRPA-FAM $\gamma$-parameter, the results for the sum rules for the two methods were found to be in good agreement.

\begin{figure*}[t]
  \centering
  \includegraphics{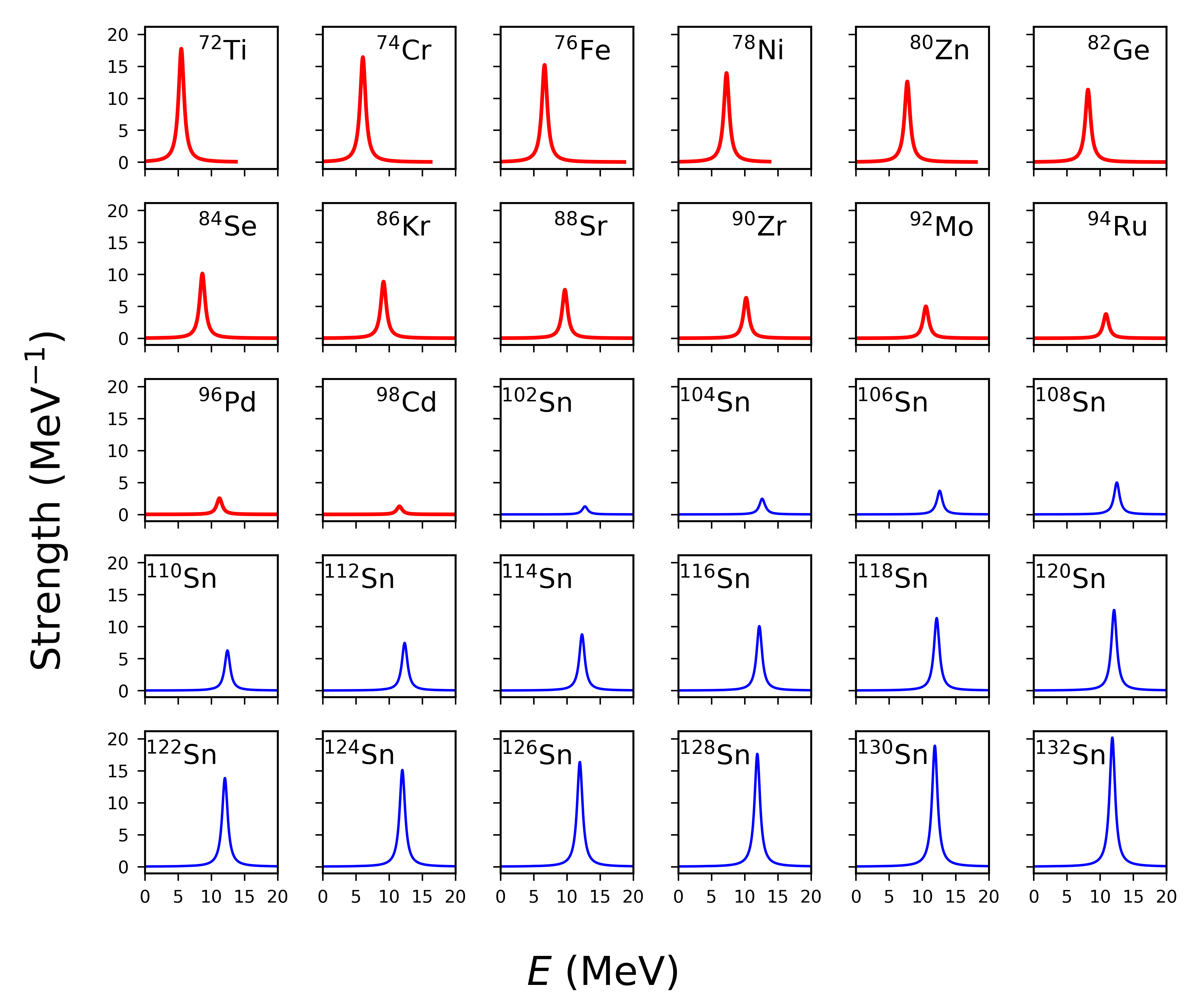}
  \caption{pnQRPA-FAM $\beta^-$ Fermi strength distributions for $Z=50$ (blue) and $N=50$ (red) isotopic and isotonic nuclear chains. A value of $0.5$ MeV was used for the pnQRPA-FAM $\gamma$ parameter. Each energy is measured wrt the g.s. of the mother nucleus.}
  \label{fig:mosaic}
\end{figure*}

We provide the relevant quantities characterizing the HFB states used in our calculations in Tables \ref{tab:HFB_states_and_IAS_energies_isotones} and \ref{tab:HFB_states_and_IAS_energies_isotopes} for the $N=50$ isotonic and $Z=50$ isotopic chains respectively. These are the total binding energy ($E_{\textrm{HFB}}$), the chemical potentials and lowest quasiparticle energies for both protons and neutrons, and the proton (neutron) pairing energy $E_{\Delta,\,\pi(\nu)}$. Finally, in the rightmost column of both tables, we provide the IAS energies obtained from pnQRPA-FAM calculations, normalized wrt the g.s. of the mother nucleus. The pairing energies differ from those found in \cite{HilaireGirodAMEDEE}, mostly due to the different treatment of the Coulomb interaction in the HFB calculation and less due to the choice of the HO basis parameters. The full pnQRPA-FAM Fermi transition strengths, from which the IAS peak energies were obtained, are presented in Fig. \ref{fig:mosaic} for the isotopic (blue) and isotonic (red) chains. We used a value of $\gamma = 0.5$ MeV for the smearing parameter in all of the pnQRPA-FAM calculations in this paper.
\begin{table}[h]
\caption{The HFB energies ($E_{\textrm{HFB}}$), proton and neutron chemical potentials ($\lambda$), and the proton pairing energies $E_{\Delta,\,\pi}$ for the $N=50$ isotonic chain. The IAS energies ($E_{\textrm{IAS},\,\textrm{M}}$) obtained from pnQRPA-FAM calculations are also included. All energies are in MeV. Pairing energies below 1 keV are given as 0.}
\label{tab:HFB_states_and_IAS_energies_isotones}
\centering
\resizebox{\columnwidth}{!}{
\begin{tabular}{cccccccc} 
 \hline
 \hline
 Nucleus&$E_{\textrm{HFB}}$&$\lambda_{\pi}$&$\lambda_{\nu}$&$E_{\textrm{q.p.},\pi}$&$E_{\textrm{q.p.},\nu}$&$E_{\Delta,\,\pi}$&$E_{\textrm{IAS},\,\textrm{M}}$\\\hline$^{72}$Ti&$-503.905$&$-24.730$&$0.206$&$1.336$&$1.561$&$-3.774$&5.49\\$^{74}$Cr&$-551.674$&$-23.230$&$-0.844$&$1.320$&$1.859$&$-4.991$&6.06\\$^{76}$Fe&$-596.470$&$-21.756$&$-1.766$&$1.321$&$2.002$&$-3.743$&6.66\\$^{78}$Ni&$-638.311$&$-17.739$&$-2.791$&$3.089$&$2.225$&$0$&7.29\\$^{80}$Zn&$-668.700$&$-14.651$&$-4.025$&$1.434$&$2.501$&$-4.542$&7.74\\$^{82}$Ge&$-696.615$&$-13.458$&$-4.883$&$1.426$&$2.449$&$-7.046$&8.18\\$^{84}$Se&$-722.186$&$-12.295$&$-3.184$&$1.437$&$-0.148$&$-7.655$&8.67\\$^{86}$Kr&$-745.422$&$-11.105$&$-5.192$&$1.527$&$0.958$&$-6.338$&9.17\\$^{88}$Sr&$-766.104$&$-9.644$&$-7.752$&$1.139$&$2.586$&$-3.062$&9.71\\$^{90}$Zr&$-783.279$&$-7.420$&$-8.707$&$1.068$&$2.562$&$0$&10.23\\$^{92}$Mo&$-796.045$&$-5.875$&$-9.405$&$1.204$&$2.427$&$-4.658$&10.54\\$^{94}$Ru&$-806.592$&$-4.869$&$-9.326$&$1.143$&$1.516$&$-5.910$&10.88\\$^{96}$Pd&$-815.201$&$-3.933$&$-11.632$&$1.110$&$2.999$&$-5.467$&11.24\\$^{98}$Cd&$-821.972$&$-3.031$&$-12.386$&$1.092$&$2.941$&$-3.513$&11.57\\\hline
 \hline
\end{tabular}
}
\end{table}
\begin{table}[h]
\caption{Same as Table \ref{tab:HFB_states_and_IAS_energies_isotones}, but for the $Z=50$ isotope chain and with neutron pairing energies ($E_{\Delta,\,\nu}$) instead of proton.}
\label{tab:HFB_states_and_IAS_energies_isotopes}
\centering
\resizebox{\columnwidth}{!}{
\begin{tabular}{cccccccc} 
 \hline
 \hline
 Nucleus&$E_{\textrm{HFB}}$&$\lambda_{\pi}$&$\lambda_{\nu}$&$E_{\textrm{q.p.},\pi}$&$E_{\textrm{q.p.},\nu}$&$E_{\Delta,\,\nu}$&$E_{\textrm{IAS},\,\textrm{M}}$\\\hline$^{102}$Sn&$-848.999$&$1.992$&$-10.885$&$0.814$&$1.197$&$-4.420$&12.73\\$^{104}$Sn&$-870.141$&$-2.878$&$-10.452$&$1.978$&$1.345$&$-7.831$&12.65\\$^{106}$Sn&$-890.461$&$-4.536$&$-10.061$&$1.152$&$1.557$&$-10.732$&12.61\\$^{108}$Sn&$-910.041$&$1.424$&$-9.708$&$-1.375$&$1.742$&$-13.106$&12.52\\$^{110}$Sn&$-928.937$&$-3.852$&$-9.373$&$3.067$&$1.751$&$-14.775$&12.44\\$^{112}$Sn&$-947.168$&$-4.731$&$-9.042$&$3.139$&$1.827$&$-15.724$&12.35\\$^{114}$Sn&$-964.730$&$-6.352$&$-8.703$&$2.666$&$1.784$&$-16.129$&12.29\\$^{116}$Sn&$-981.608$&$-9.636$&$-8.360$&$0.183$&$1.731$&$-16.288$&12.22\\$^{118}$Sn&$-997.810$&$-7.869$&$-8.030$&$2.742$&$1.677$&$-16.362$&12.16\\$^{120}$Sn&$-1013.380$&$-8.086$&$-7.728$&$3.316$&$1.693$&$-16.202$&12.11\\$^{122}$Sn&$-1028.372$&$-8.686$&$-7.452$&$3.361$&$1.650$&$-15.557$&12.05\\$^{124}$Sn&$-1042.830$&$-7.293$&$-7.194$&$1.279$&$1.537$&$-14.249$&12.01\\$^{126}$Sn&$-1056.784$&$-10.087$&$-6.945$&$3.311$&$1.453$&$-12.165$&11.96\\$^{128}$Sn&$-1070.244$&$-9.734$&$-6.700$&$2.173$&$1.390$&$-9.201$&11.92\\$^{130}$Sn&$-1083.214$&$-10.316$&$-6.453$&$1.980$&$1.344$&$-5.219$&11.88\\$^{132}$Sn&$-1095.682$&$-12.359$&$-4.143$&$3.258$&$2.579$&$0$&11.84\\\hline
 \hline
\end{tabular}
}
\end{table}

\begin{figure}[h]
  \centering
  \includegraphics[width=\columnwidth]{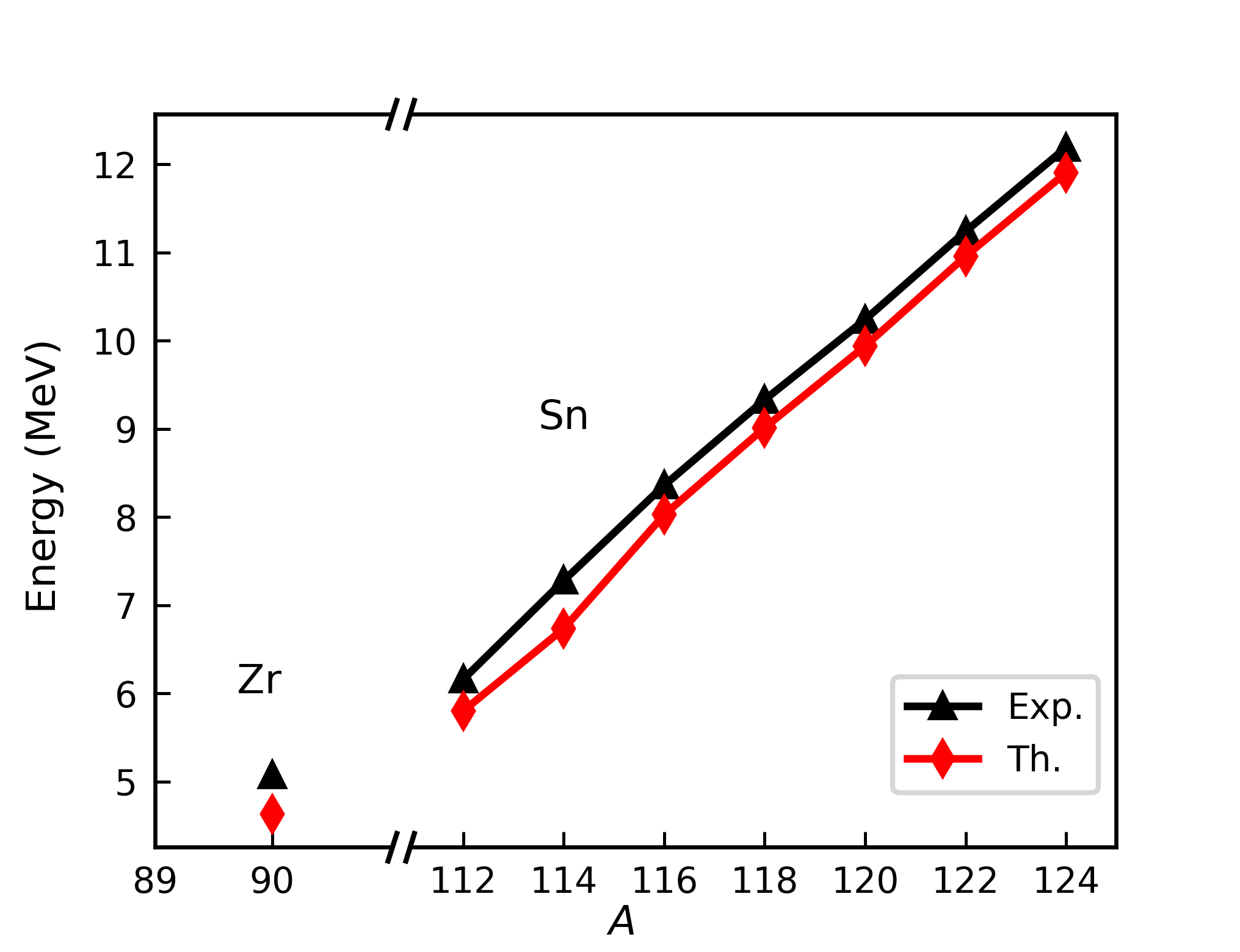}
  \caption{Comparison of the obtained theoretical (Th.) IAS energies $E_{\textrm{IAS},\,\textrm{D}}$ to experimental (Exp.) data \cite{Janecke:1991hxb, Pham:1995zz}. The binding energy differences required for the normalization of the theoretical results as by equation (\ref{eq:normalization_DN}) are from \cite{Wang:2021xhn}.}
  \label{fig:exp_comparison}
\end{figure}

From this Figure, we observe the main features of the IASes along nuclear chains, such as the increase of the peak height with increasing proton-neutron asymmetry. We observe also that the IAS energies increase with the proton number along the isotonic chain, as a direct consequence of the increase of the Coulomb potential, the Coulomb contribution to the total binding energy, going from 5.49~MeV in $^{72}$Ti to 11.57~MeV in $^{98}$Cd. By contrast, for a fixed proton number, the position of the IAS varies much less, changing by only $\approx 1$~MeV from $^{102}$Sn to $^{132}$Sn. This is mainly a geometrical effect related to the increasing size of the nucleus. We also compare the obtained results with available experimental data. In Fig. \ref{fig:exp_comparison} we present the theoretical and experimental IAS energies for $^{90}$Zr and $^{112-124}$Sn.
We observe that the Gogny D1S interaction reproduces the observed trends well, as the theoretical predictions and the experimental data are in good agreement. This is not surprising, since the dominant contribution to the IAS is the Coulomb potential. A single exact origin for the difference between theory and experiment cannot be pinpointed in this case. As discussed in \cite{roca2018nuclear}, several effects, such as vacuum polarization or the finite size of the proton, may contribute to this small difference in a non-trivial way, since they may partially cancel each other. Their direct implementation in our pnQRPA-FAM solver is not possible either, because they are either perturbative corrections to the g.s. or would imply important changes in how the interaction has been adjusted, thus requiring a refit of its parameters.

\subsection{Self-consistency and Coulomb-exchange term considerations}
\label{sec:pairing}
\begin{figure*}[t]
  \centering
  \includegraphics{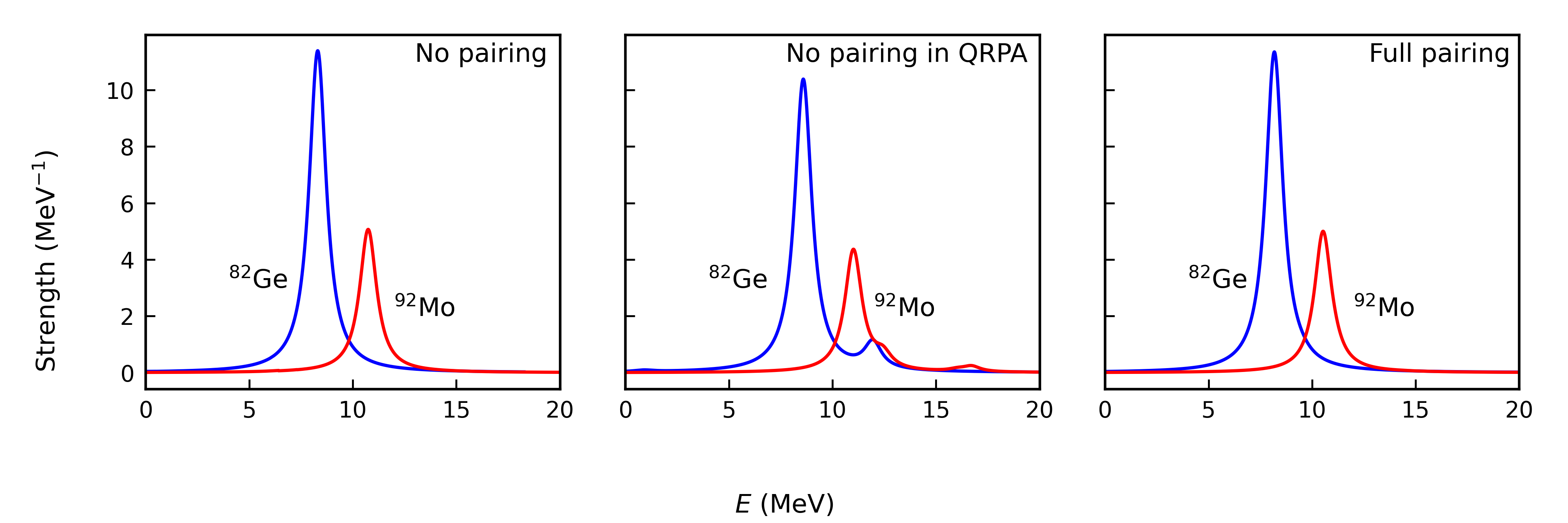}
  \caption{pnQRPA-FAM $\beta^{-}$ Fermi transition strengths for $^{82}$Ge and $^{92}$Mo using different treatments of the pairing in the calculations. On the left panel the pairing is turned off at both HFB and pnQRPA stages. On the middle panel the pairing is included at the HFB stage but not in the pnQRPA calculations. On the right panel the pairing is included self-consistently at both HFB and pnQRPA stages.}
  \label{fig:pairing_panels}
\end{figure*}

The importance of the self-consistency of the calculations, i.e. using the same interaction at both the HFB and the (pn)QRPA stages of the calculations \cite{schunck:book}, has been stressed in several works \cite{sil2006effects,peru2008role,losa2010linear}. Neglecting some terms of the residual interactions may shift the centroids of giant resonances or move spurious states away from zero energy. In Fermi transitions, neglecting some terms of the residual interaction can modify the resonance drastically. Several papers \cite{Paar:2004re, Fracasso:2005yi, Niu:2016grq, Borzov:2020cov} have pointed out the importance of including the complete pairing interaction in the isovector channel. The spin-singlet isovector pairing is dominant in nuclei \cite{baroni2010partial}, but in ground-state calculations the proton-neutron channel is usually neglected, since the main contributions arise mainly from the proton-proton and neutron-neutron matrix elements. When dealing with the physics of the IAS, this is no longer the case, and the residual interaction associated with the proton-neutron pairing plays a very important role. As an illustrative example, in Fig. \ref{fig:pairing_panels}, we present three different pnQRPA-FAM calculations for $^{82}$Ge and $^{92}$Mo.
In the left panel, the pairing has been neglected at both the HFB and pnQRPA-FAM stages. In this case we observe the single-peak structure discussed above. In the middle panel, the HFB calculations include pairing, but the pairing-channel residual interaction was set to $\delta\Delta = \delta\Delta^* = 0$ in the pnQRPA-FAM calculations. In this case, for both nuclei, the main IAS peak fragments into two or more peaks at higher energies, together with a general reorganization of the total strength. It should be noted that these calculations still fulfill the sum rule, which demonstrates that the sum rule cannot be considered a sufficient condition to validate the calculations. On the right panel, the pnQRPA-FAM calculations included the pn-pairing, according to pairing fields of the HFB calculations. In the present study only the central part of the interaction contributes to the charge-exchange pairing. In this case we observe no fragmentation, and instead obtain a single IAS peak similar to the results in the left panel.

\begin{figure}[h]
  \centering
  \includegraphics[width=\columnwidth]{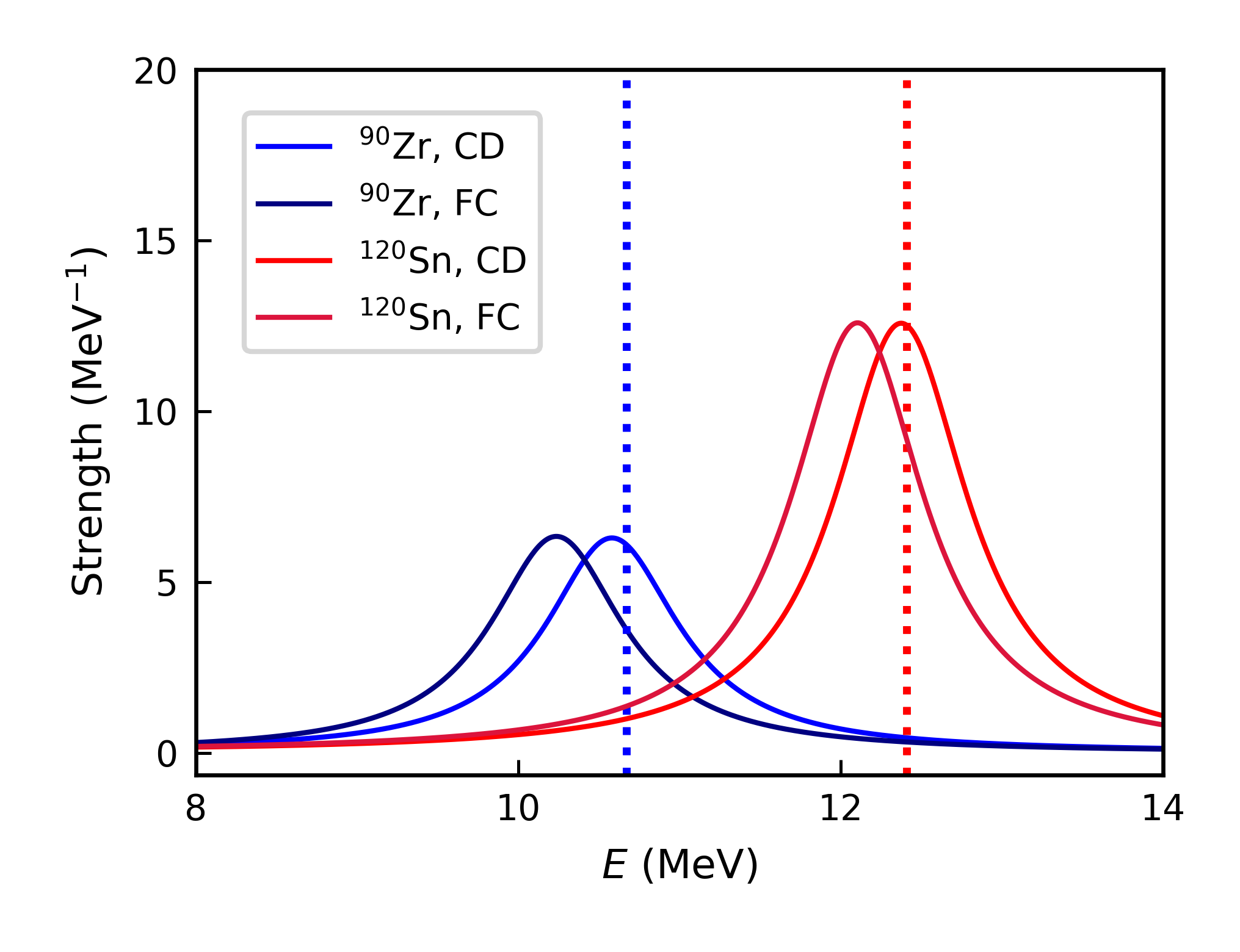}
  \caption{pnQRPA-FAM $\beta^{-}$ Fermi transition strengths calculated on top of HFB states with exact treatment of the Coulomb interaction (FC) and with HFB states with Salter approximation for the exchange part of the Coulomb interaction (CD) for $^{90}$Zr and $^{120}$Sn. The experimental IAS energies for these nuclei are also plotted as dashed lines.}
  \label{fig:coulomb_direct}
\end{figure}

It should be noted that the Gogny D1S interaction used in the calculations of this paper was originally fitted including only the direct term of the Coulomb interaction in the HFB matrices \cite{Decharge:1979fa,Berger:1991zza}. Here we have used the full Coulomb interaction instead, i.e., the direct plus exchange terms, and it is worth discussing how this affects the results. Fig. \ref{fig:coulomb_direct} illustrates the pnQRPA-FAM $\beta^{-}$ Fermi strength for $^{90}$Zr and $^{120}$Sn. These calculations were ran on top of HFB states which were obtained in calculations with (FC for full Coulomb) and without (CD for Coulomb direct) the Coulomb exchange term in HFB fields.
The use of the DC only leads to a small shift upward in energy, but as far the same procedure is applied for both the g.s. and the  pnQRPA-FAM the single-peak structure does not change. As discussed previously in the context of the results in \cite{roca2018nuclear}, additional effects arising from a better treatment of Coulomb interaction do not add up in an intuitive way. For example, we notice that the exact treatment of the full Coulomb interaction in HFB (FC) slightly worsens the agreement between theoretical and experimental data, which is not surprising for an effective interaction fitted with a different implementation of the Coulomb interaction.

\subsection{Unphysical contaminations in pnQRPA-FAM strength function for non-hermitian operators}
\label{sec:contaminations}
Equation (\ref{eq:pnQFAM_strength}) contains both physical contributions to the strength coming from the first term on the rhs inside the square brackets, and unphysical contributions coming from the second term. When the underlying HFB state represents a mother nucleus $\prescript{N}{Z}{\textrm{M}}$ and the operator $\hat{F}$ a $\beta^{-}$ transition, the physical contributions represent transition strength for the operator $\hat{F}$ into states $\ket{A_{\chi}}$ of the daughter nucleus $\prescript{N-1}{Z+1}{\textrm{D}}_{-}$ in the form of Lorentzian peaks centered around the pnQRPA eigenvalues $\Omega_{\chi}$ with a full width at half maximum (FWHM) of $2\gamma$. The unphysical contributions, on the other hand, represent transition strength for the operator $\hat{F}^{\dagger}$ into states $\ket{A_{\chi}}$ of the daughter nucleus $\prescript{N+1}{Z-1}{\textrm{D}}_{+}$. They are also $2\gamma$-FWHM Lorentzians, but they are centered around the energies $-\Omega_{\chi}$. This duality of the physical and unphysical contributions has implications for e.g. finite-temperature pn(Q)RPA-FAM calculations utilizing the equal filling approximation \cite{Shafer:2016etk, Ney:2020mnx}. As can be seen from equation (\ref{eq:pnQFAM_strength}), the unphysical contributions diminish when the energy $\Omega$ increases, as they are located entirely on the negative real axis, and contaminate the pnQRPA-FAM transition strengths on the positive side only by the tails of their Lorentzians. Consequently, the contaminations also diminish when $\gamma$ decreases, as this localizes the Lorentzians more strongly around the energy at which they are centered, and causes the tails to decay faster.

\begin{figure}[h]
  \centering
  \includegraphics[width=\columnwidth]{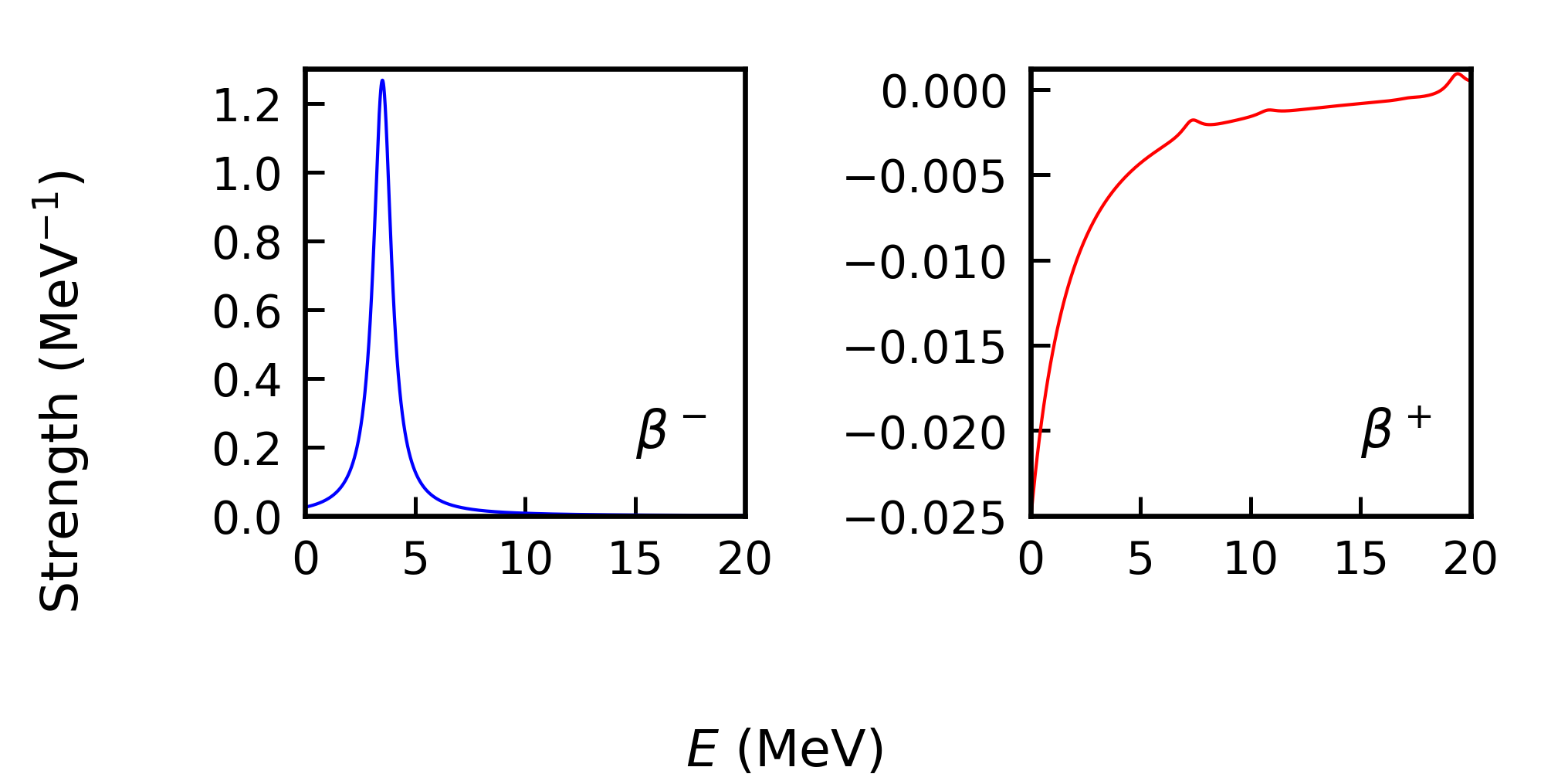}
  \caption{pnQRPA-FAM $\beta^{-}$ (left panel) and $\beta^{+}$ (right panel) Fermi transition strengths for $^{98}$Cd. The energies have not been normalized wrt any state for clarity, and represent the unmodified QRPA eigenvalues.}
  \label{fig:beta_minus_beta_plus}
\end{figure}

If the transition strengths mediated by $\hat{F}$ and $\hat{F}^{\dagger}$ are roughly equal in magnitude, and $\gamma$ is chosen to be reasonably small, the unphysical contributions can be neglected, which is typically the case in charge-conserving QRPA-FAM, where the operators are hermitian. However, if the transition to one direction is strongly favoured over the other, the physical or unphysical contributions can dominate over the other. This is always the case in zero-temperature pnQRPA-FAM \footnote{In finite-temperature pnQRPA-FAM the physical contribution can be extracted from the full strength function using algebraic manipulations owing to the fact that the sum over states in the finte-temperature pnQRPA-FAM strength function runs over both the initial and the final states \cite{Ravlic:2022yvg}.} Fermi transitions for nuclei with $N\neq Z$, where an excess of nucleons of one species in mother nucleus leads to a strongly preferred direction for the transition. All of the nuclei considered in this paper have $N>Z$ and thus the preferred direction for the transition is $\beta^-$, for which this phenomenon is a non-issue. But for $\beta^{+}$ transitions this is a problem. We illustrate this for $^{98}$Cd in Fig. \ref{fig:beta_minus_beta_plus}, where we present the $\beta^-$ and $\beta^+$ Fermi transition strengths.
We can see in the right panel of the Figure that for the $\beta^+$ transition the physical contributions to the $^{98}$Ag states, appearing as small bumps in the curve, are entirely drowned out by the unphysical contribution coming from the negative tail of the $^{98}$In IAS centered at $-\Omega_{\textrm{IAS}}$, and the overall strength is negative for most of the illustrated 0-20 MeV range.

There are a number of ways of eliminating the effect of the unphysical contaminations from the $\beta^{+}$ strength. In principle, one approach would be to decrease the $\gamma$ parameter. This can lead problems regarding computational cost, however, as sharper, more localized peaks require a finer energy step size especially near peaks, and thus the pnQRPA-FAM calculations need to be conducted for a larger number of points for the same energy range. The number of iterations needed to reach convergence for energies close to the peak can also increase, further exacerbating the problem. Another way is to use contour integration \cite{Mustonen:2014bya, Hinohara:2015qra}. The exact strength $B_{\chi}(F)$ to the state $\ket{A_{\chi}}$ is the residue of the function $S(F)$ at the energy $\Omega_{\chi}$, i.e.
\begin{equation}
    B_{\chi}(F) = |\braket{A_{\chi}|\hat{F}|\textrm{QRPA}}|^2 = \textrm{Res}\left[S(F), \Omega_{\chi}\right].
\end{equation}
The residue can be computed via contour integration
\begin{equation}
    \textrm{Res}\left[S(F), \Omega_{\chi}\right] = \frac{1}{2\pi\textrm{i}}\oint_C\textrm{d}\omega S(F;\,\omega),
\end{equation}
where the only pole enclosed by the contour $C$ is the one located at the energy $\Omega_{\chi}$. Contour integration methods for (pn)QRPA-FAM strengths and sum rules have been discussed in detail in \cite{Hinohara:2015qra}.

\begin{figure}[h]
  \centering
  \includegraphics[width=\columnwidth]{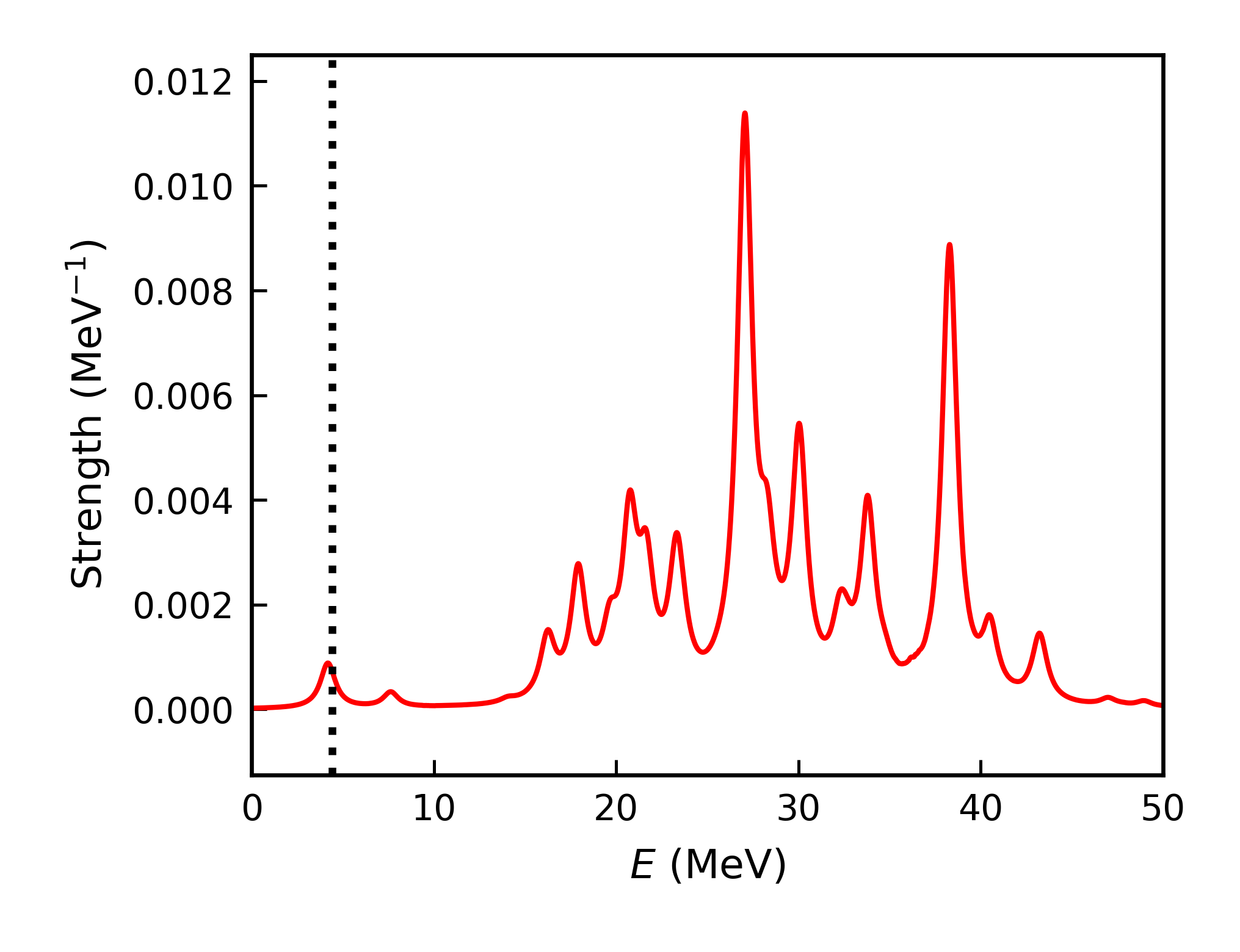}
  \caption{pnQRPA-FAM $\beta^{+}$ Fermi transition strengths (solid red line) for $^{98}$Cd plotted along with the $Q$-value of the decay (dashed black line). The unphysical contribution coming from the IAS of the $\beta^{-}$ has been removed in the manner described in the text. The energies are normalized wrt the g.s. of the daughter nucleus.}
  \label{fig:Cd98_beta_plus}
\end{figure}

A third way to reduce the unphysical contributions, which we present in this paper, is to remove them directly by adding a counter term of equal but opposite magnitude on top of the unphysical IAS pole after conducting the pnQRPA-FAM calculation. In Fermi transitions in particular, where the vast majority of the contributions come from a single IAS state $\ket{A_{\textrm{IAS}}}$ of energy $\Omega_{\textrm{IAS}}$, we can approximate equation (\ref{eq:pnQFAM_strength}) as
\begin{equation}
    \begin{split}
        &-\frac{1}{\pi}\textrm{Im}\,S(F;\omega) \approx \\& \frac{\gamma}{\pi}\sum_{\chi}\left[\frac{|\braket{A_{\chi}|\hat{F}|\textrm{pnQRPA}}|^2}{(\Omega - \Omega_{\chi})^2 + \gamma^2} - \frac{|\braket{A_{\textrm{IAS}}|\hat{F}^{\dagger}|\textrm{pnQRPA}}|^2}{(\Omega + \Omega_{\textrm{IAS}})^2 + \gamma^2}\right],
    \end{split}
\end{equation}
i.e. we approximate the unphysical contributions as coming solely from the IAS reached via the $\hat{F}^{\dagger}$ transition operator centered around the energy $-\Omega_{\textrm{IAS}}$. If $-\Omega_{\textrm{IAS}}$ and $|\braket{A_{\textrm{IAS}}|\hat{F}^{\dagger}|\textrm{pnQRPA}}|^2$ are obtained in some manner, the unphysical contribution arising due to this state can be directly deducted from the above equation. To illustrate this, we performed this procedure for the $\beta^+$ Fermi strength in $^{98}$Cd and present the results in Fig. \ref{fig:Cd98_beta_plus}.
We computed the Fermi transition strength to the isobaric analogue state for the reaction $^{98}$Cd $\rightarrow$ $^{98}$In by utilizing complex contour integration. The numerical integration was conducted using adaptive quadrature with a stepsize of $2^{-k}$ of the total integration interval length, and a depth of $k=4$. To obtain the value of $-\Omega_{\textrm{IAS}}$, we started with the origin of the circular contour enclosing the IAS pole with radius $10^{-3}$ MeV. We then fine-tuned the obtained $-\Omega_{\textrm{IAS}}$ value by adding the counter term to the obtained pnQRPA-FAM $\beta^{+}$ strength, plotted the strength, and adjusted the $-\Omega_{\textrm{IAS}}$ value to align more closely with the energy of the unphysical pole.

We can see in Figure \ref{fig:Cd98_beta_plus} that the resulting strength distribution appears to be reasonable. It should be mentioned that for the purposes of the present case the fine-tuning of the $-\Omega_{\textrm{IAS}}$ was altogether unnecessary, as the IAS energy obtained via contour integration was already sufficiently accurate for the tails of the unphysical pole and counter term to cancel each other on the positive side of the energy axis. The primary disadvantage of this method of purifying the strengths of unphysical contaminations is that if the unphysical contributions come from several instead of just a single highly-contributing state, all of them need to be individually removed.

\section{Conclusions}
\label{sec:conclusions}
In this paper we have studied the isobaric analogue states of nuclei in the $Z,\,N = 50$ isotopic and -tonic chains by utilizing pnQRPA-FAM approach. We have presented the first computational implementation of a Gogny D1S interaction in pnQRPA-FAM calculations. We have tested that our implementation is fully consistent by verifying the restoration of isospin symmetry in the absence of the Coulomb interaction, and by checking numerically that the Fermi transition sum rule is fulfilled. The convergence for the sum rule was found to be slower than in a corresponding MpnQRPA calculation due to the Lorentzian spreading of the states. Our pnQRPA-FAM code has been benchmarked by cross-checking its results and those of the MpnQRPA. We have discussed the role of self-consistency through three calculations for $^{82}$Ge and $^{92}$Mo: without pairing, with pairing only in the HFB calculation, and with full pairing. We showed that if pairing is not treated self-consistently, the main IAS peak can fragment into several states that carry significant strength, in agreement with prior studies on the topic. The impact of the Slater approximation used for the exchange part of the Coulomb interaction in HFB calculation has been analyzed. Only a minor change in the IAS energy was observed, inducing no significant change in the transition strength.

Our results for the $\beta^{-}$ Fermi strength distributions are in line with existing literature, and the IAS energies in good agreement with experiment for the nuclei for which data for the comparison is available. The unphysical contributions to pnQRPA-FAM $\beta^{-}$ Fermi strength for $^{98}$Cd were insignificant, whereas the corresponding $\beta^{+}$ Fermi strength was completely dominated by the unphysical contribution coming from the transition to the IAS in the opposite direction. We demonstrated a method to purify the strengths of this contamination, and obtained physical $\beta^{+}$ Fermi strength for $^{98}$Cd this way.

A natural continuation of the research presented in this paper is to consider Gamow-Teller strengths using a Gogny interaction within pnQRPA-FAM framework. This would enable computation of allowed $\beta$-decay half-lives using contour integration methods as discussed in \cite{Mustonen:2014bya}. In contrast to the Fermi operator, for which only the isovector pairing channel contributes, the GT operator carries non-zero spin and therefore probes additional components of the nuclear interaction \cite{Niu:2016grq}.

The pnQRPA-FAM approach is also of interest in its own right for the virtue of being able to conduct pnQRPA calculations using a large number of shells considerably faster than MpnQRPA implementations. This capability could be especially useful in the studies to the quenching of the weak axial-vector coupling constant $g_{\textrm{A}}$. Research into the two primary causes for the quenching, namely the nuclear many-body deficiency of the utilized wave functions and the absence of two-body currents, is a highly active area of research \cite{Gysbers:2019uyb, Hellgren:2025rap, Wang:2026kdq}, and large-scale pnQRPA-FAM calculations could probe their respective and interrelated roles that they play in the observed quenching.

\section{Acknowledgements}
\label{sec:acknowledgements}
We thank G. Colò and X. Mougeot for sharing their respective expertise with us. The calculations were performed using computational resources from CCRT
(IRENE supercomputer). We would like to sincerely thank the Transversal Program for Numerical Simulation Skills for the financial support it provided for our research. This support was essential to the completion of this work and to the preparation of this article.

\bibliography{references.bib}

\end{document}